\documentclass[journal]{IEEEtran}
\usepackage{amsmath,amsfonts}
\usepackage{array}
\usepackage[caption=false,font=footnotesize]{subfig}
\usepackage{stfloats}
\usepackage{url}
\usepackage{graphicx}
\usepackage{cite}
\usepackage{booktabs}
\usepackage{eso-pic}
\AddToShipoutPictureBG*{\AtPageLowerLeft{\raisebox{0.33in}{\makebox[\paperwidth]{\parbox{\textwidth}{\fontsize{6.5}{7.8}\selectfont
\copyright~2027 IEEE. Personal use of this material is permitted. Permission from IEEE must be obtained for all other uses, in any current or future media, including reprinting/republishing this material for advertising or promotional purposes, creating new collective works, for resale or redistribution to servers or lists, or reuse of any copyrighted component of this work in other works.}}}}}
\newcommand{\LevelOneRadius}{30~m}
\newcommand{\LevelTwoTTC}{10~s}
\newcommand{\LevelThreeTTC}{5~s}
\newcommand{\SiteSpeedLimit}{20~km/h}
\newcommand{\BufferWidth}{2~m}
\newcommand{\PredStep}{0.5~s}
\newcommand{\PredHorizon}{10~s}
\newcommand{\Wdist}{0.85}
\newcommand{\Wdir}{0.15}
\newcommand{\Dmax}{60~m}
\newcommand{\Hmargin}{0.15}
\newcommand{\ValidityPeriod}{0.5~s}
\newcommand{\LinkSecurity}{WPA2-PSK, with username/password access to the local MQTT broker}
\newcommand{\LocTrials}{20}
\newcommand{\LocErrHeadset}{3.10~m}
\newcommand{\LocErrCorrected}{0.08~m}
\newcommand{\LatencySamples}{1000}
\newcommand{\LatencyTotalValue}{175.7}
\newcommand{\LatencyTotal}{\LatencyTotalValue~ms}
\newcommand{\LatencyRSUValue}{146.9}
\newcommand{\LatencyRSU}{\LatencyRSUValue~ms}
\newcommand{\LatencyTxValue}{19.2}
\newcommand{\LatencyTx}{\LatencyTxValue~ms}
\newcommand{\LatencyRenderValue}{3.2}
\newcommand{\LatencyRender}{\LatencyRenderValue~ms}
\newcommand{\RenderSamples}{20}
\newcommand{\RenderErrRawValue}{0.71}
\newcommand{\RenderErrRaw}{\RenderErrRawValue~m}
\newcommand{\RenderErrCompValue}{0.26}
\newcommand{\RenderErrComp}{\RenderErrCompValue~m}
\newcommand{\RenderSpeed}{15.9~km/h}
\newcommand{\PredErrHalfSecond}{0.48~m}
\newcommand{\ScenATrials}{20}
\newcommand{\ScenBTrials}{20}
\begin{document}

\title{A Field-Validated Framework Integrating Digital Twins and Augmented Reality for Pedestrian Blind-Spot Safety Assistance}

\author{Tao~Yu$^{1}$,~\IEEEmembership{Member,~IEEE,}
Kaito~Morita$^{1}$,~\IEEEmembership{Student Member,~IEEE,}
Kei~Sakaguchi$^{1}$,~\IEEEmembership{Senior Member,~IEEE,}
Firooz~B.~Saghezchi$^{2}$,~\IEEEmembership{Senior Member,~IEEE,}
Haris~Gacanin$^{2}$,~\IEEEmembership{Fellow,~IEEE}%

\thanks{This work was supported in part by the Japan Science and Technology
Agency (JST) through the Adopting Sustainable Partnerships for Innovative
Research Ecosystem (ASPIRE) program under Grant JPMJAP2517; by the Institute
of Science Tokyo--RWTH Aachen Strategic Partnership Fund (SPF) 2026 Seed Fund
under Grant SFIST021; by the National Institute of Information and
Communications Technology (NICT), Japan, under JUNO Grant 22404; and by the
German Federal Ministry of Research, Technology and Space (BMFTR) through the
6GEM+ Transfer Hub under Grant 16KIS2409K, the VICTOR6G project under Grant
16KIS2547, and the GEM-X project under Grant 16KISS004K. \textit{(Corresponding author: Tao Yu.)}}
\thanks{$^{1}$T.~Yu, K.~Morita, and K.~Sakaguchi are with the Department of
Electrical and Electronic Engineering, School of Engineering, Institute
of Science Tokyo, Tokyo 152-8552, Japan (e-mail: yutao@ieee.org;
\{morita, sakaguchi\}@mobile.ee.titech.ac.jp).}
\thanks{$^{2}$F.~B.~Saghezchi and H.~Gacanin are with the Chair for
Distributed Signal Processing, RWTH Aachen University, 52074 Aachen,
Germany (e-mail: \{saghezchi, harisg\}@dsp.rwth-aachen.de).}
}

\maketitle

\begin{abstract}
At a blind intersection, pedestrians need warnings that locate hidden vehicles and track them as roadside coverage changes. This paper presents a hierarchical digital-twin (DT) framework for augmented reality (AR) glasses. The serving roadside unit (RSU) detects occluded hazards and predicts their motion. The wide-area DT uses pedestrian heading to anticipate the next RSU. The glasses use observation age to position the overlay and determine when the cue expires. Field demonstrations showed warnings before direct visibility and service resumption after transfer. In 24 matched comparisons using recorded route logs, heading advanced the switch command by a median of 10.57~m relative to distance alone. The median interval from the new RSU's first update to the first conflict warning was about 11~s with heading and 2--3~s with distance alone. With reactive roaming, all 24 trips had a gap in fresh observations (median 2.21~s). In all 14 reactive conflict trips, the warning expired before the first display from the new RSU. Vehicle identity persisted across six controlled transfers. Roadside correction reduced position error on all ten walks, and delay compensation reduced rendering error on all 85 vehicle passes. The glasses withdrew expired cues when updates stopped.
\end{abstract}


\section{Introduction}

Pedestrians are among the most vulnerable road users in urban traffic, especially at intersections and other occlusion-prone locations where approaching vehicles, bicycles, or micromobility users may remain outside direct line-of-sight (LoS) until the last moment. Although traffic safety technologies have advanced substantially, most progress has been made on the vehicle side, including advanced driver-assistance functions and connected-vehicle safety services \cite{mmwv2x,abdi2024advancing}. As a result, pedestrians still lack a practical and continuous mechanism to perceive hidden risks in a timely and intuitive manner. This limitation is particularly critical in dense urban scenes with buildings, roadside infrastructure, parked vehicles, and mixed traffic, where crossing and yielding decisions are often made with incomplete situational awareness.

Prior studies have tried to support pedestrians through smartphone-based alerts or infrastructure-assisted warning systems~\cite{teixeira2023sensing,elhamdani2020pedestrian}. However, smartphone interfaces usually require pedestrians to look away from the road and often provide weak spatial alignment between warning information and real-world hazards, which limits usefulness in time-critical situations. Augmented reality (AR) glasses can convey the position and motion of a hidden vehicle in the pedestrian's view. ARCAS combined roadside LiDAR and headset tracking to warn pedestrians at a crossing~\cite{wang2025arcas}. To place the overlay, the system needs the wearer's pose in roadside coordinates and the vehicle's predicted position at display time. We evaluate this sensing and delivery pipeline by measuring where and when the glasses display the hidden vehicle. The same hazard states can also drive audio or haptic cues.

AR glasses, infrastructure-assisted sensing, and digital-twin-based traffic representation together provide a promising technological basis for improving pedestrian safety~\cite{wang2022mdt,chenx2021offloading}. In principle, roadside sensing can detect hidden objects, while a digital twin (DT) can maintain a real-time representation of dynamic traffic participants and the surrounding road environment for pedestrian-facing visualization~\cite{wang2024smdtnavigation}. Recent work examines foundation models for prognostics and health management~\cite{han2026phm} and language-model agents for traffic signal control~\cite{lai2025llmlight}. In a hierarchical DT, such methods could help the supervisory layer coordinate multiple RSUs. The serving RSU and the glasses handle time-critical warnings locally.

Three gaps matter to a pedestrian approaching successive intersections. First, changing the serving roadside unit (RSU) can interrupt an active cue or break its association with the vehicle ahead. Second, headset drift and vehicle motion during delivery can shift the overlay away from the vehicle's true position. Third, the cue must convey the urgency of a developing conflict and clear when the conflict ends or its observations expire. We address these gaps at the pedestrian's display.

The authors' conference paper~\cite{morita2026ccnc} introduced the prototype on which this work builds. It described the local and wide-area DT, LiDAR-assisted position correction, latency compensation, and a three-level warning interface, and demonstrated them at one intersection with one RSU. This work extends assistance across successive intersections and measures continuity at the glasses. Route-level continuity requires the glasses to place the same target correctly and distinguish fresh observations from expired ones. The contributions are as follows.

\begin{itemize}
\item \textbf{Route-level continuity.} The wide-area DT uses pedestrian heading to anticipate the next serving RSU. Adding heading to distance lets the new RSU start serving the glasses earlier, leaving more time before the first conflict warning. We follow the same vehicle across sources and compare the duration of freshness gaps at the glasses under proactive and reactive transfer.

\item \textbf{Motion-consistent registration.} Surveyed marks provide a reference for measuring position drift along the route. Calibrated angular offsets quantify overlay alignment through a head turn and return. Within-pass comparisons test delay compensation during turns, braking, and changes in delay. Replaying the recorded paths at higher speeds extends the analysis beyond the site speed limit.

\item \textbf{Hazard state and validity.} A common state links occlusion, predicted conflict, and urgency to the displayed cue. Conflict, non-conflict, and yielding approaches test its timing and selectivity. Fault injections show when the glasses withdraw stale cues and how the serving RSU maintains local warnings during a supervisory outage.
\end{itemize}

The rest of this paper is organized as follows. Section II reviews related work and clarifies the research gap. Section III introduces the problem formulation, system requirements, and overall architecture. Section IV presents the proposed methodology. Section V describes the experimental setup, field trials, and trace evaluation. Section VI reports and discusses the results. Finally, Section VII concludes the paper.

\section{Related Work and Research Gap}
\label{sec:related_work}

\subsection{Pedestrian Safety Support in ITS and V2X}
\label{ssec:ped_safety}

Pedestrian support has long been studied in ITS and V2X along two main directions: infrastructure-assisted RSU sensing/warning pipelines and smartphone-based pipelines using Personal Safety Message (PSM) exchange~\cite{teixeira2023sensing, abdi2024advancing, elhamdani2020pedestrian}. However, most existing schemes remain driver-centric: risk information is mainly used for vehicle-side warning and control, while pedestrians receive limited spatially actionable support~\cite{abdi2024advancing, elhamdani2020pedestrian}. Smartphone-based approaches also suffer from urban localization error and communication instability. Mobile edge computing (MEC) brings collision prediction closer to the road user~\cite{nguyen2020c2p,teixeira2023sensing}.
ETSI ITS and 3GPP are standardizing V2P/VRU support. ETSI TS 103 300 defines the VRU framework and Vulnerable Road User Awareness Message (VAM)~\cite{etsi_ts103300_2,etsi_ts103300_3}. 3GPP specifies V2X support for the Evolved Packet System in TS~23.285~\cite{3gpp_ts23285} and for the 5G System in TS~23.287~\cite{3gpp_ts23287}.

\subsection{AR-Based Blind-Spot Visualization and Hazard Warning}
\label{ssec:ar_blindspot}
AR provides a natural interface for displaying spatially registered safety information. On the driver side, AR and Head-Up Display (HUD) warnings have been shown to improve behavior when approaching pedestrian crossings~\cite{calvi2020effectiveness}, and Maruta \emph{et~al.} demonstrated AR blind-spot rendering over mmWave V2X~\cite{maruta2021blindspot}. Pedestrian-side systems have also progressed: ARCAS combined roadside LiDAR and headset tracking to improve time-to-collision margins~\cite{wang2025arcas}, SafeARCross introduced warning arrows and virtual traffic lights for safer road crossing~\cite{silva2024safearcross}, and mixed-reality studies compared awareness-message modalities for vulnerable road users~\cite{vonsawitzky2022hazard}. However, outdoor pedestrian AR remains challenged by limited visibility, end-to-end latency, registration errors, and depth perception.

\subsection{Digital Twins for Traffic Safety and Cooperative Perception}
\label{ssec:dt_safety}

DTs are increasingly used in ITS to maintain synchronized representations of traffic states and support safety-oriented coordination across sensing, communication, and computing layers. Representative work includes cloud--edge--device DT architectures and broader surveys of transportation DT systems~\cite{wang2022mdt, irfan2024dtsurvey, chen2025dtvehicle}, while safety-focused applications have explored cooperative intersection control, proactive risk-aware mobility analytics, and cloud-assisted visual guidance~\cite{wang2022dtcooperative, li2025dtdima, liu2020sensorfusion}. Local intersection twins support cooperative driving~\cite{wang2024augmented}. Pedestrian-centric DT examples focus on single-intersection warning systems or co-simulation-based validation~\cite{fu2024peddt,wang2023nextgenpedveh}.

\subsection{Wearable AR Localization, Delay Compensation, and Service Continuity}
\label{ssec:loc_delay_continuity}

For safety-critical pedestrian AR, three capabilities must be jointly addressed: precise wearable localization, delay-aware rendering, and service continuity across multiple RSU coverage areas. Mobile AR Visual-Inertial Odometry (VIO) supports accurate short-term relative pose estimation and improved absolute pose estimation~\cite{liu2023vioapr}, but does not ensure persistent global registration on long outdoor walks. AR offloading can minimize device energy use under a latency constraint~\cite{chenx2021offloading}. Edge-SLAM splits visual simultaneous localization and mapping between the device and the edge~\cite{benali2020edgeslam}. Multi-cell MEC research has developed migration and resource-allocation strategies under mobility~\cite{liang2021multicell,liang2022twotimescale}. Even when service migration succeeds, a warning on the glasses can briefly disappear. At the glasses, we check whether the first update from the new RSU still identifies the same vehicle. If the old observation expires before that update is displayed, the interval from expiry to display is the \emph{freshness gap}.

\section{Problem Formulation, System Requirements, and Architecture}

\subsection{Target Scenario}

\begin{figure}[t]
\centering
\includegraphics[width=0.99\columnwidth]{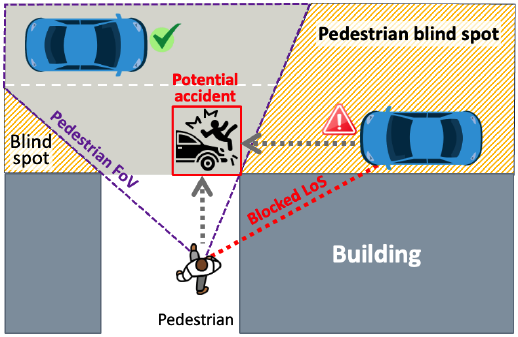}
\caption{Typical target scenario of pedestrian blind-spot assistance at an occlusion-heavy urban intersection.}
\label{fig:target_scenario}
\end{figure}

This work considers pedestrian safety assistance at occlusion-heavy urban intersections, where buildings, parked vehicles, and other traffic participants can block direct LoS. In such environments, pedestrians may need to decide whether to cross, stop, or yield before potentially hazardous objects become directly visible, as illustrated in Fig.~\ref{fig:target_scenario}.

\begin{figure}[t]
\centering
\includegraphics[width=0.99\columnwidth]{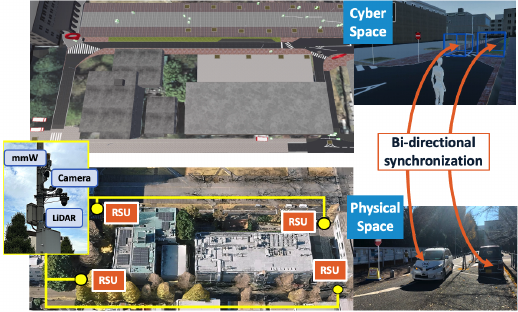}
\caption{Example digital-twin view of traffic participants and road context. LiDAR supplies the vehicle tracks in this evaluation.}
\label{fig:smdt}
\end{figure}

The scenario assumes that traffic states within and around the intersection can be observed by infrastructure-mounted sensors and represented in a hierarchical smart mobility DT \cite{yu2024iofdt,wang2024smdtnavigation}, as illustrated in Fig.~\ref{fig:smdt}. Pedestrian wearable devices send pose information to the serving RSU and receive safety assistance through a wireless network.

\subsection{System Requirements and Design Objectives}

A deployable pedestrian blind-spot assistance system must satisfy five requirements. First, AR guidance must remain spatially aligned with hidden traffic participants and relevant road context during pedestrian motion. Otherwise, correctly detected hazards may be rendered at misleading positions. Second, assistance must be delivered with sufficient lead time to support appropriate pedestrian actions before direct LoS perception becomes available. Third, assistance must remain continuous as pedestrians move across RSU coverage areas, since temporary interruption of safety information can directly undermine support at subsequent conflict points. Fourth, AR guidance must remain selective, interpretable, and actionable, highlighting only the information necessary for situational awareness and action. Fifth, the assistance must fail safe. The glasses must reject stale, replayed, or forged states and tell the pedestrian when assistance is unavailable. Without that notice, an empty display could suggest that the road is clear.

\begin{figure*}[t]
  \centering
  \includegraphics[width=0.98\textwidth]{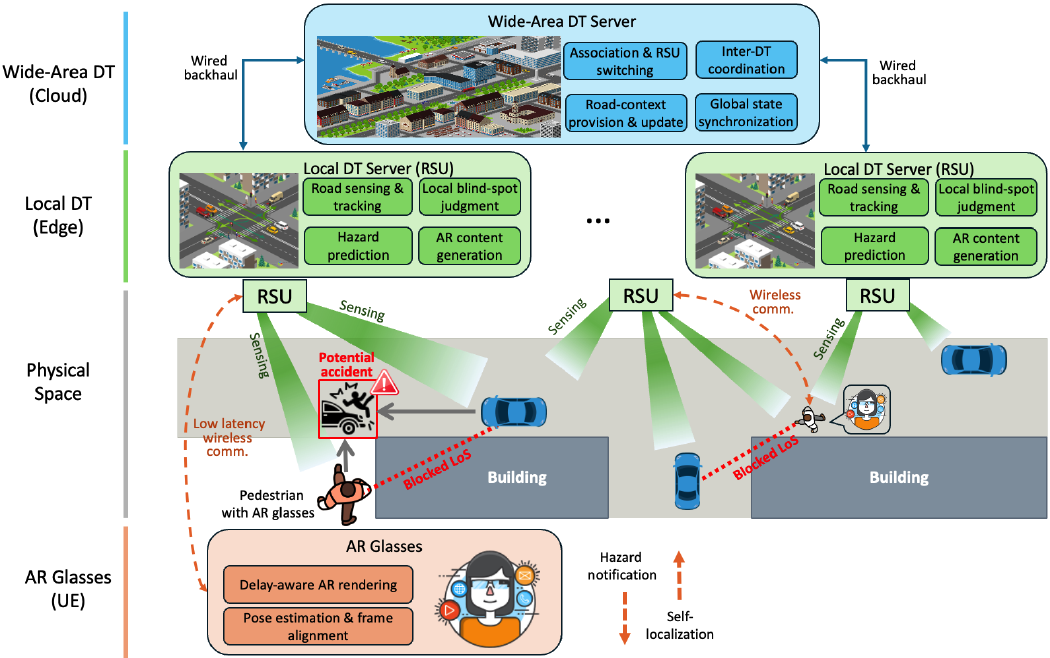}
  \caption{Hierarchical architecture for local runtime pedestrian assistance at the serving RSU and supervisory provisioning/coordination at the wide-area layer.}
  \label{fig:sec3_system_architecture}
\end{figure*}

\subsection{System Architecture}

The proposed system uses a hierarchical architecture with three interacting entities: roadside units (RSUs), AR glasses, and a DT server (Fig.~\ref{fig:sec3_system_architecture}).

The serving RSU runs the local real-time assistance loop, the AR glasses serve as the pedestrian-side rendering endpoint, and the server-side DT handles provisioning and control-plane coordination across sensing domains.

\subsection{End-to-End Operational Workflow}

\begin{figure*}[t]
  \centering
  \includegraphics[width=514.44228pt]{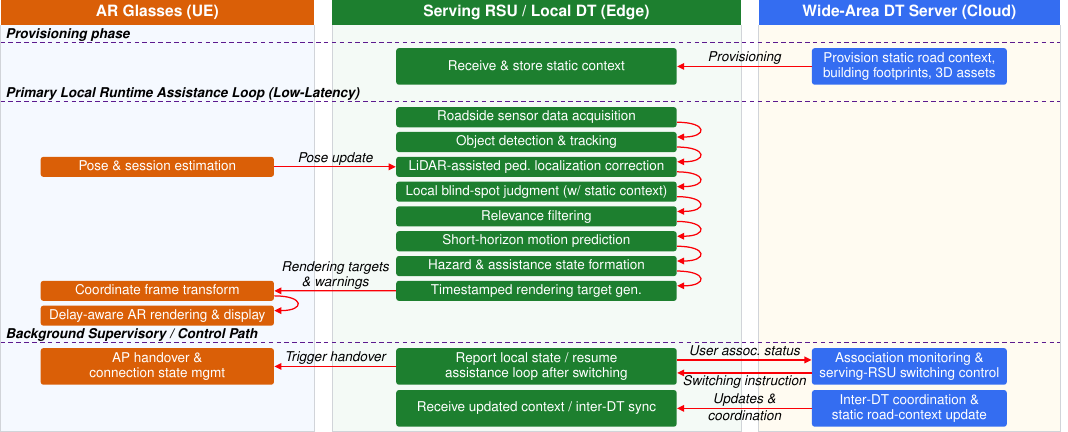}
  \caption{End-to-end workflow of the proposed framework, illustrating provisioning, local runtime assistance, and supervisory coordination for service continuity across multiple RSU coverage areas. The serving RSU sends timestamped forecasts for display-time compensation at the glasses.}
  \label{fig:sec3_workflow}
\end{figure*}

The system operates through a local runtime assistance loop centered on the serving RSU, while provisioning and supervisory continuity coordination are handled in the background, as illustrated in Fig.~\ref{fig:sec3_workflow}. Static road-context information is provisioned in advance from the wide-area DT layer to the relevant RSU. At runtime, the serving RSU detects and tracks traffic participants, receives the pedestrian pose from the AR glasses, corrects the pedestrian's position with LiDAR, and selects hidden objects that pose a potential hazard. For each selected object, it predicts a short-horizon trajectory, assigns a warning level, and sends both over the wireless link with the observation time. The glasses estimate the end-to-end latency of each update and interpolate the received trajectory at the expected display time. Finally, the AR glasses render the received assistance states into AR frames and display them as spatially aligned visual cues and risk-dependent notifications.

In the background, the server-side DT supervises continuity by managing user association and coordinating serving-RSU switching. The newly selected RSU resumes the local assistance loop after transition.

\section{Proposed Methodology}

\subsection{Safety-Relevant Selection of Hidden Objects and Hazard-State Formation}

The serving local DT reduces roadside observations to a compact set of hidden, safety-relevant hazard states.

For each tracked traffic participant $i$ in the serving local DT, the system first determines whether the object is directly visible from the pedestrian's current viewpoint. The hidden-state indicator is defined as
\begin{equation}
h_i(t)=
\begin{cases}
1, & \text{object $i$ is occluded}\\
0, & \text{otherwise}
\end{cases}
\end{equation}
where occlusion is determined by whether the LoS between the pedestrian and object $i$ is blocked by static road context.

At time $t$, the serving RSU predicts the pedestrian position $\hat{p}_p(t+s)$ and tracked object position $\hat{p}_i(t+s)$ at the same future time $t+s$, where $0\le s\le T_{\mathrm{h}}$ and $T_{\mathrm{h}}$ is the prediction horizon. The predicted separation is
\begin{equation}
D_i(t,s)=\left\lVert \hat{p}_i(t+s)-\hat{p}_p(t+s)\right\rVert
\end{equation}
and the predicted time for the vehicle center to enter the open disk of radius $W$ around the predicted pedestrian position is
\begin{equation}
\tau_i(t)=\inf\left\{ s\in[0,T_{\mathrm{h}}] \mid D_i(t,s)<W \right\}
\end{equation}
with $\tau_i(t)=\infty$ when no such time exists. The prototype uses $W=$~\BufferWidth{} and $T_{\mathrm{h}}=$~\PredHorizon{}.

\begin{table}[t]
\caption{Notification Levels of a Hidden Object and Their Presentation}
\label{tab:levels}
\centering
\renewcommand{\arraystretch}{1.15}
\begin{tabular}{c p{2.6cm} p{4.0cm}}
\hline
\textbf{Level} & \textbf{Condition} & \textbf{Presentation} \\
\hline
3 & $\tau_i\le\tau_3$ & Object box, evasive instruction, direction, time to collision \\
2 & $\tau_3<\tau_i\le\tau_2$ & Object box, hazard type, direction, time to collision \\
1 & Eligible hidden track, $\tau_i>\tau_2$ & Object box \\
0 & otherwise & None \\
\hline
\end{tabular}
\end{table}

Table~\ref{tab:levels} maps each eligible hidden track to a cue. In the single-intersection prototype, Level~1 admitted a hidden object within \LevelOneRadius{} of the pedestrian~\cite{morita2026ccnc}. A vehicle is eligible if the serving local DT tracks it on a monitored approach and it is hidden from the pedestrian. At Level~1, the glasses show only the vehicle's bounding box. Levels~2 and~3 are conflict warnings. The conflict look-ahead is $\tau_2$ and the urgent threshold is $\tau_3$. A newly acquired vehicle enters at the level warranted by its current state.

The prototype uses $\tau_2=$~\LevelTwoTTC{} to communicate a developing conflict and $\tau_3=$~\LevelThreeTTC{} to reserve time for interpreting the urgent instruction and stopping. At the nominal urgent boundary, the mean delivery latency of \LatencyTotal{} leaves 4.82~s at the display. In a visual stop-signal task, Tirosh and Sparrow~\cite{tirosh2004gait} measured mean stopping times of 0.46 and 0.57~s for younger and older walkers, respectively.

The output of this stage is the hazard set
\begin{equation}
\mathcal{H}(t)=\left\{ i \mid h_i(t)=1,\ \ell_i(t)\geq 1 \right\}
\end{equation}
where $\ell_i(t)\in\{0,1,2,3\}$ denotes the notification level assigned by the serving RSU to vehicle $i$ at time $t$ (Table~\ref{tab:levels}).

\subsection{Motion-Consistent AR Registration and Delay-Aware Rendering}

\begin{figure}[t]
\centering
\subfloat[Infrastructure-assisted localization correction for AR registration]{%
\includegraphics[width=0.99\columnwidth]{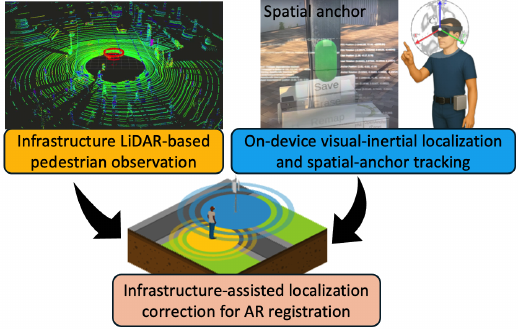}}\\[0.5em]
\subfloat[Rendering-target generation with end-to-end latency compensation]{%
\includegraphics[width=246.20526pt]{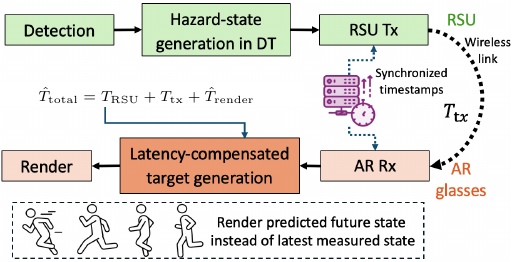}}
\caption{Motion-consistent AR registration and delay-aware rendering: (a) infrastructure-assisted localization correction combining roadside LiDAR observations with AR-device pose estimation; (b) latency-compensated rendering target generation based on estimated end-to-end latency.}
\label{fig:reg_delay_support}
\end{figure}

Outdoor pedestrian AR is affected by wearable localization drift and end-to-end delay between infrastructure perception and AR visualization. Localization correction and latency compensation are jointly handled within a single motion-consistent rendering pipeline (Fig.~\ref{fig:reg_delay_support}).

First, the pedestrian pose is aligned between the AR-device frame and the serving local DT frame. The AR glasses estimate the pedestrian pose in the AR-device frame and send the pose update to the serving RSU. The serving RSU maps this pose to the serving local DT frame and uses roadside LiDAR observations to reduce headset-only localization drift during outdoor walking. LiDAR corrects the pedestrian position, while the headset orientation is retained for viewpoint alignment, which gives the corrected state
\begin{equation}
\bar{x}_p(t)=\bigl(\bar{p}_p(t),\, v_p(t),\, R_p(t)\bigr)
\end{equation}
where $\bar{p}_p(t)$ is the LiDAR-corrected pedestrian position in the serving local DT frame, and $v_p(t)$ and $R_p(t)$ are the pedestrian velocity and the retained headset orientation.

For an object at distance $d$, small errors in pedestrian position and headset orientation both displace the overlay. If their lateral contributions are centered and uncorrelated, the root-mean-square (RMS) lateral registration error is approximately
\begin{equation}
e_{\mathrm{reg}}\approx\sqrt{e_p^{2}+\left(d\,\theta_e\right)^{2}}
\label{eq:reg_error}
\end{equation}
where $e_p$ is the RMS lateral position error and $\theta_e$ is the RMS heading error in radians. Position correction acts on the first term. The second term grows with distance. At 20~m, a one-degree orientation error shifts the overlay by about 0.35~m.

Second, each selected object is drawn where it is at the display time. The end-to-end latency is
\begin{equation}
T_{\mathrm{total}} = T_{\mathrm{RSU}} + T_{\mathrm{tx}} + T_{\mathrm{render}} \mathbin{+} T_{\mathrm{mw}}
\label{eq:total_latency}
\end{equation}
where $T_{\mathrm{RSU}}$, $T_{\mathrm{tx}}$, and $T_{\mathrm{render}}$ denote RSU-side sensing and processing delay, communication delay, and wearable rendering delay. Here $T_{\mathrm{mw}}$ accounts for interstage middleware time in the end-to-end record. The glasses compensate for delay because the transmission time is known only after an update arrives. The serving RSU predicts the short-horizon trajectory $\hat{x}_i(\cdot)$ of each selected object on a time grid of step $\Delta=$~\PredStep{} and sends it together with the observation time. For each update, the AR client obtains $T_{\mathrm{RSU}}$ and $T_{\mathrm{tx}}$ from timestamps on NTP-synchronized clocks. It adds the estimated rendering time $\hat T_{\rm render}=3.2$~ms and draws the object at
\begin{equation}
\tilde{x}_i(t)=\hat{x}_i\!\left(t+\hat{T}_{\mathrm{total}}\right)
\end{equation}
where $\hat{T}_{\mathrm{total}}$ is the resulting latency estimate and $\tilde{x}_i(t)$ is the latency-compensated rendering target, obtained by linear interpolation on the grid.

Without compensation, an object moving at speed $v$ is drawn behind its true position by about $vT_{\mathrm{total}}$. For an interpolation weight $a=\hat T_{\rm total}/\Delta\in[0,1]$, the triangle inequality gives the following upper bound on rendering error
\begin{equation}
e_{\rm comp}\le (1-a)e_0+a e_\Delta+e_{\rm path}+e_{\rm time}
\label{eq:comp_error}
\end{equation}
Here $e_0$ and $e_\Delta$ are the position errors at observation and forecast time. The path term compares linear interpolation between the reference endpoints with the reference path at the estimated display time. The timing term is the distance between the reference positions at the estimated and actual display times, about $v|\hat T_{\rm total}-T_{\rm total}|$ at locally constant speed. Reference positions at both ends of the forecast interval allow all terms to be evaluated on the same frames.

The AR client then aligns the target with the headset view and renders it.

\subsection{Action-Oriented Multi-Level Notification and Dual-Mode Presentation}

Hazard-oriented presentation uses a staged warning policy (Table~\ref{tab:levels}). The notification level assigned by the serving RSU is sent to the glasses together with the predicted trajectory.

When no hidden hazard is selected, the system switches to safe-road-space augmentation. Static road objects behind the occlusion are shown as cues that help the pedestrian interpret the occluded road geometry and recognize the absence of an immediate hidden hazard. The presentation mode is
\begin{equation}
m(t)=
\begin{cases}
1, & \text{if } \exists\, i \in \mathcal{H}(t)\\
2, & \text{otherwise}
\end{cases}
\end{equation}
where $m(t)=1$ denotes hazard-oriented presentation and $m(t)=2$ denotes safe-road-space augmentation. Safe-road-space cues are shown only while valid updates keep arriving (Section~IV-E), so that they cannot be read as a clear road after the assistance has stopped.

\subsection{Mobility-Aware Multi-RSU Service Continuity}

\begin{figure}[t]
\centering
\includegraphics[width=247.16930pt]{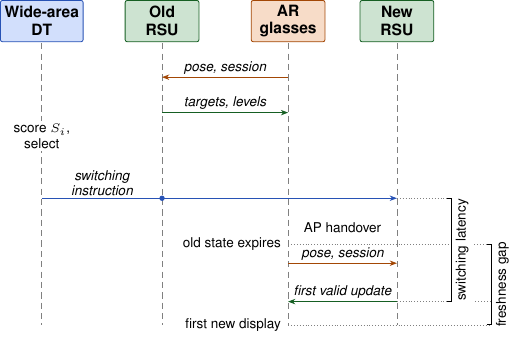}\par
\caption{Serving-RSU transition. Switching latency runs from the trigger logged at the server to the first valid new-source reception at the glasses. A freshness gap occurs if the old state expires before the first new-source display.}
\label{fig:transition}
\end{figure}

With reactive roaming, the glasses stay on the current access point until the link fails. New updates stop while the glasses scan for another access point and reconnect. Even before link loss, the current RSU may be unable to see the hazard ahead. The proactive command identifies the next RSU while the old link is still usable, so reassociation can start before link loss.

The next serving RSU is selected proactively from the pedestrian's current position and motion direction. The selection score is
\begin{equation}
S_i = w_{\mathrm{dist}}\left(1-\frac{d_i}{d_{\max}}\right) + w_{\mathrm{dir}}\cos\theta_i
\end{equation}
where $d_i$ is the distance from the pedestrian to candidate RSU $i$, $d_{\max}$ is the normalization range, and $\theta_i$ is the angular difference between the pedestrian's moving direction and the direction toward RSU $i$. The score favors RSUs that are near the pedestrian and ahead in the walking direction. The wide-area DT authorizes a switch once the best candidate exceeds the current one by a hysteresis margin $\eta$
\begin{equation}
S_{\mathrm{best}} > S_{\mathrm{cur}} + \eta
\end{equation}
which prevents repeated switching near a coverage boundary. The prototype uses $w_{\mathrm{dist}}=$~\Wdist{}, $w_{\mathrm{dir}}=$~\Wdir{}, $d_{\max}=$~\Dmax{}, and $\eta=$~\Hmargin{}.

On the straight segment joining two RSUs a distance $B$ apart, let $s$ be distance walked from the old RSU toward the new one. The score of the new RSU minus that of the old RSU is $w_{\rm dist}(2s-B)/d_{\max}+2w_{\rm dir}$. Let $w_D$ denote the distance weight in the distance-only policy and $w_P$ the distance weight in the heading policy. Solving for the two crossings of the same margin $\eta$ gives the advance
\begin{equation}
\Delta s = \frac{w_{\rm dir}d_{\max}}{w_P}
 +\frac{\eta d_{\max}}{2}\left(\frac{1}{w_D}-\frac{1}{w_P}\right).
\label{eq:heading_advance}
\end{equation}
The heading term alone contributes 10.59~m at fixed distance weight. The distance-only policy uses $w_D=1$, whereas $w_P=0.85$, yielding a predicted threshold advance of 9.79~m.
For general bearings the directional advantage is $w_{\rm dir}(\cos\theta_{\rm new}-\cos\theta_{\rm cur})$. A forward candidate gets the largest heading bonus, a lateral one gets zero, and a rearward one is penalized. Reducing $\eta$ would lower every candidate's threshold equally.

At the physical layer, the AR device performs AP handover (Fig.~\ref{fig:transition}). At the application layer, the DT server coordinates the transition by updating the serving-RSU association and issuing the corresponding switching instructions to the involved local DTs. Both RSUs map vehicle tracks into the calibrated site frame. In the overlap, the system predicts the old track's position at the time of the first observation from the new RSU. It matches the new track to the existing global vehicle identifier using the position difference and agreement in direction of travel. The new RSU uses the pedestrian pose, its own vehicle observations, and the local occlusion map to recompute the warning level. In the controlled transfers of Section~V-C, a scenario script supplies the upstream vehicle track to the old source. The first update from the new RSU can therefore change the warning level for the same vehicle.

\subsection{Validity Supervision and Failure Handling}

The fifth requirement governs the display during failures and attacks. The threat model trusts the glasses, the RSUs and their local message brokers, the wide-area DT server, the wired backhaul, and the time source. An outsider on the wireless link between the serving RSU and the glasses can inject forged updates, replay recorded updates, or suppress delivery. The assets are the integrity, freshness, and availability of the warnings and of the service association, and the confidentiality of the pedestrian pose. In the prototype, the link is protected by \LinkSecurity{}.

Every update carries its source, a sequence number, and the observation time. The client accepts updates from its serving source and checks observation age. At display time $t$, a state observed at $t_o$ is fresh while $t-t_o\le T_{\mathrm{v}}$. Once the last valid observation exceeds this age limit, the client withdraws all cues, including safe-road-space cues, and displays an unavailability notice. A repeated or delayed update does not extend the validity of an older observation. The validity limit $T_{\mathrm{v}}=$~\ValidityPeriod{} spans five nominal 10~Hz update periods and caps observation age at the one-step forecast horizon. Table~\ref{tab:failures} gives the detection rule and intended response for each failure or attack.

\begin{table*}[t]
\caption{Failures and Attacks, Detection, and Intended Response. Fault Trials Cover Rows 1--3. Rows 4--8 Specify Design Responses.}
\label{tab:failures}
\centering
\renewcommand{\arraystretch}{1.12}
\begin{tabular}{p{3.9cm} p{5.6cm} p{7.2cm}}
\hline
\textbf{Case} & \textbf{Detection} & \textbf{Intended response} \\
\hline
Wireless link lost or suppressed & No valid update at the AR client within $T_{\mathrm{v}}$ & Withdraw all cues and show the unavailable notice. Resume with the first fresh update \\
RSU sensing or processing stopped & Observation time no longer advances, or no update within $T_{\mathrm{v}}$ & Same as above. Request reassignment if another RSU has valid coverage \\
Wide-area DT server or backhaul lost & Supervisory heartbeat missing at the RSU & Continue the local assistance loop with the provisioned road context. Suspend serving-RSU transitions \\
Replayed or delayed update & Sequence number or observation time not newer than the last accepted update & Discard the update \\
Forged update & Source authentication fails & Discard the update \\
Clock synchronization lost & Time offset outside its bound, or implausible observation times & Suspend delay compensation. Show the unavailable notice when freshness cannot be established \\
Headset tracking or anchor lost & Tracking state reported by the headset & Suspend spatial overlays until the pose is re-established \\
Transition not completed & No valid update from the new RSU within the transition timeout & Keep the old source while it is fresh. Otherwise show the unavailable notice and reselect \\
\hline
\end{tabular}
\end{table*}

\section{Experimental Methodology}

\subsection{Evaluation Objectives and Experiment Design}

The study is organized around four evaluation questions. \textit{RQ1} evaluates localization and AR registration accuracy by comparing headset-only positioning with LiDAR-assisted correction along the walking route and measuring angular error at the display. \textit{RQ2} assesses timeliness through latency decomposition, short-horizon trajectory prediction, and delay-compensation experiments that measure rendering error across speeds, maneuvers, and delay conditions. \textit{RQ3} asks whether hidden hazards are identified correctly and whether each warning level is shown early enough. \textit{RQ4} asks whether the assistance stays valid while the serving RSU changes and what the pedestrian sees when a component fails. RQ1 and RQ2 address the first requirement in Section~III-B, RQ3 the second and fourth, and RQ4 the third and fifth.

\subsection{Prototype System and Deployment Environment}

\begin{figure*}[t]
\centering
\includegraphics[width=0.99\textwidth]{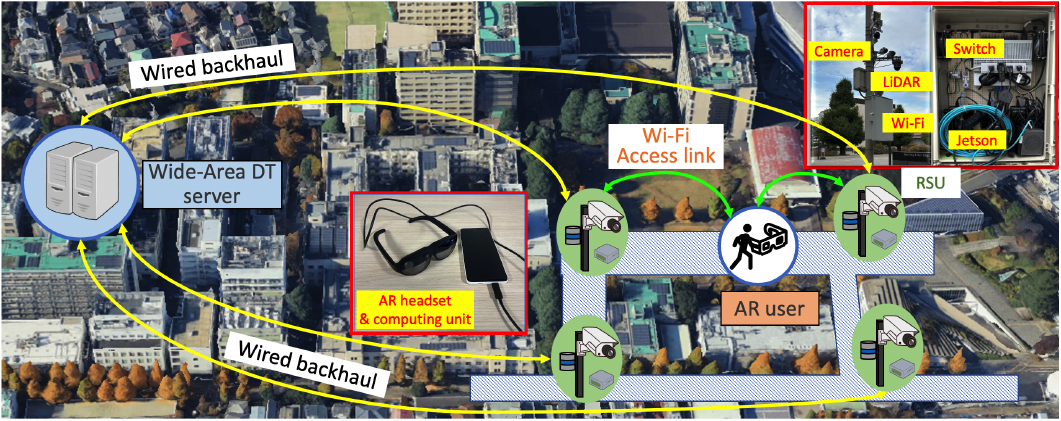}
\caption{Field deployment and communication topology of the implemented prototype, illustrating the local assistance path and the supervisory coordination path. Vehicle tracks for the warnings come from roadside LiDAR.}
\label{fig:deployment_layout}
\end{figure*}

Table~\ref{tab:prototype_config} summarizes the hardware and software configuration, and Fig.~\ref{fig:deployment_layout} shows the physical deployment and communication topology, highlighting the separation between the local runtime assistance path and the supervisory/control path.

\begin{table}[t]
\caption{Prototype Hardware and Software Configuration}
\label{tab:prototype_config}
\centering
\renewcommand{\arraystretch}{1.15}
\begin{tabular}{p{2.0cm} p{5.2cm}}
\hline
\textbf{Component} & \textbf{Specification / Role} \\
\hline
RSU & RoboSense RS-LiDAR-80, NVIDIA Jetson AGX Orin, local hazard- and assistance-state generation, and Wi-Fi access point for the AR-terminal link \\
AR terminal & XREAL Light with XREAL Beam Pro for pedestrian pose estimation, frame alignment, rendering, and notification delivery \\
DT server & Workstation running the Unity-based wide-area DT for supervisory coordination, serving-RSU switching support, and static road-context provisioning \\
Middleware & Ubuntu 20.04 LTS, ROS2 Galactic, MQTT, and JSON-formatted runtime/control-plane interfaces \\
Perception stack & Autoware-based LiDAR object detection, tracking, short-horizon trajectory prediction, and hazard state generation \\
AR stack & Unity, XREAL NRSDK, and spatial-anchor initialization for AR registration \\
Synchronization & NTP-synchronized clocks with timestamped-message-based end-to-end delay measurement\\
\hline
\end{tabular}
\end{table}

The prototype was deployed at the Smart Mobility Field on the Ookayama Campus of the Institute of Science Tokyo. The system consisted of a wide-area digital-twin server, four RSUs, and an AR headset.

The low-latency path was the Wi-Fi link between the serving RSU and the AR terminal, whereas RSU--server synchronization used a wired backhaul.

For runtime alignment, the AR terminal first initialized the pedestrian pose relative to spatial anchors associated with RSU locations, and the serving RSU used LiDAR-based pedestrian observations to correct the wearable localization estimate and reduce accumulated drift.

\subsection{Experimental Scenarios and Evaluation Protocols}

\begin{figure}[t]
\centering
\includegraphics[width=0.99\columnwidth]{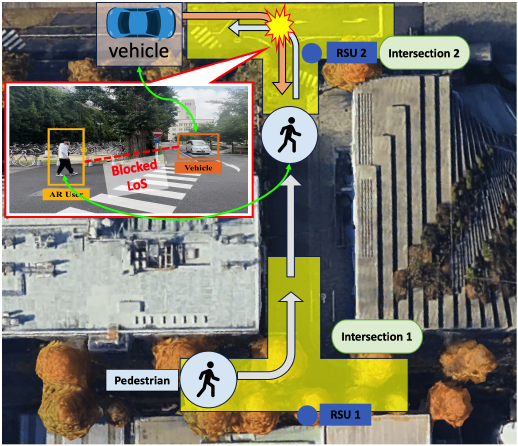}
\caption{Illustration of the field scenarios used to evaluate the proposed pedestrian blind-spot assistance framework.}
\label{fig:scenario_overview}
\end{figure}

\begin{figure}[t]
\centering
\includegraphics[width=0.99\columnwidth]{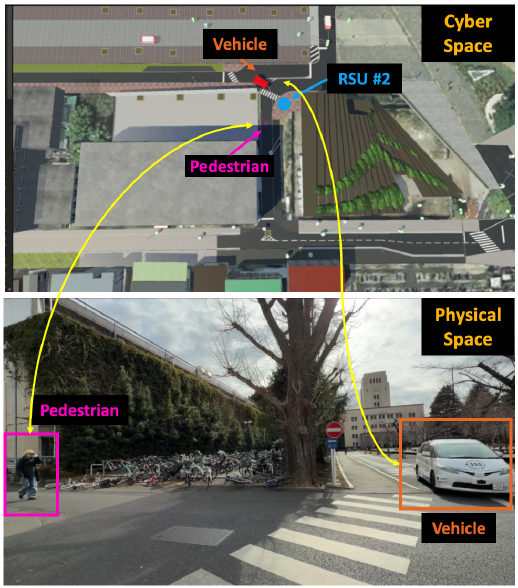}
\caption{The same pedestrian and vehicle in the digital twin (top) and at the campus intersection (bottom).}
\label{fig:results_opening_scene}
\end{figure}

Figure~\ref{fig:scenario_overview} shows the fixed-route campus demonstrations, where a pedestrian wore the glasses and a vehicle approached the intersection. Figure~\ref{fig:results_opening_scene} pairs the roadside scene with its DT view. For the route comparison, we replayed recorded roadside and glasses logs through the deployed software stack. Table~\ref{tab:protocol} summarizes the trace evaluation by experimental unit, condition, and outcome. The campus speed limit is \SiteSpeedLimit{}.

\begin{table}[t]
\caption{Trace Evaluation Units, Conditions, and Display Outcomes}
\label{tab:protocol}
\centering\footnotesize\setlength{\tabcolsep}{4pt}
\begin{tabular}{@{}>{\raggedright\arraybackslash}p{.24\columnwidth} >{\raggedright\arraybackslash}p{.33\columnwidth} >{\raggedright\arraybackslash}p{.35\columnwidth}@{}}
\toprule
Unit & Conditions & Outcome (RQ) \\
\midrule
72 routine trips & Three policies, two releases, non-conflict, yield & Warning timing and freshness gap (3, 4) \\
18 controlled trips & Six upstream-track inputs per policy, with imposed loss for D/R & Target identity, position jump, freshness (4) \\
10 walks & Six marks and three viewing phases & Position and overlay offset (1) \\
85 passes & Speed, maneuver, added delay or jitter & Paired rendering error and speed replay (2) \\
15 fault events & Link, sensing or server loss & Withdrawal, recovery, local delivery (4) \\
\bottomrule
\end{tabular}
\end{table}

The fixed-route Scenario~A evaluates whether the system delivers staged hazard notifications before direct LoS becomes available at a single intersection. After initialization and pose alignment, an AR-equipped pedestrian approaches an occluded intersection while a vehicle approaches from a blind direction. \ScenATrials{} trials were conducted under the same route, visibility, and vehicle-motion setting. Logs recorded hidden-object state, notification level, displayed cue, and warning timing.

Scenario~B crosses two intersections. The glasses show road context at the first intersection. The pedestrian moves from RSU~1 to RSU~2 when approaching the second blind corner. Assistance resumed in all \ScenBTrials{} fixed-route traversals. The 90 route traces span six sessions, with policy order rotated across sessions. We grouped the 72 routine traces into 24 blocks matched by session, nominal vehicle speed, and approach condition, with one trip per policy in each block. The policies are heading plus distance (P), distance only (D, unit distance weight), and reactive reconnection after link loss (R). The release reference for all three policies was the pedestrian's cue at $y=20$~m. Within each speed group, trips were matched by release condition: nominal release targeted warning onset after the planned transfer, and early release brought it closer. Each policy covers seven conflicts per release timing, seven non-conflicting approaches (vehicle already past or moving away), and three yielding approaches. Each approach contains at most one vehicle target. Vehicle speed was 10, 15, or 20~km/h.

Six controlled P trips use a scripted upstream vehicle track at the old RSU. Its entry line lies 62~m before conflict and direct visibility begins 4.2~m before conflict. In five trips, the serving RSU assigns the cue level using Table~\ref{tab:levels}. In the sixth, the script sets the first update from the new RSU to Level~3 to test delivery of an urgent cue. Twelve D/R companion trips impose old-track loss 1.2~s before their respective switches. We score these as loss injections and compare policies only on the 72 routine trips with common tracking conditions.

Scenario~C evaluates registration and rendering. Ten walk traces cover six surveyed marks at 10~m intervals on a 50~m route with a corner. At each mark, the wearer faces a physical target, turns the head away, and faces the target again. Headset-only and corrected positions are logged for the same walk. The rendering protocol includes 45 passes (three speeds, three maneuvers, five repeats per cell). At 15~km/h, 30 further straight or turning passes add 50, 100, or 200~ms on the RSU network interface. Ten passes add 100~ms with $\pm50$~ms jitter. Each pass records observations, one-step forecasts, latency, and compensated and uncompensated positions.

Five link interruptions and five sensing interruptions each last 10~s. Each set includes both hazard and road-context displays. In five further conflict approaches, the supervisory server is disconnected after the local session is established. We examine whether the glasses receive fresh, changing warning levels from the serving RSU.

Speed replay uses the last of five passes for validation in each of the 17 speed, maneuver, and delay conditions. The other four supply the reference path $p(t)$, measured observation $z(t)$, one-step forecast $f(t)$, and recorded latency sequence. At $k$ times the recorded speed, the reference position is $p(t+kT_{\rm total})$, interpolated linearly at the effective display time. The compensated position is $z+k(\hat T_{\rm total}/\Delta)(f-z)$, using the logged latency estimate. This preserves the observed position noise and scales the forecast velocity, including its error, by $k$. Frames beyond the reference trace are excluded. At $k=1$ we compare the four-pass mean with the withheld pass in each cell. For each maneuver, a cross-speed check doubles the speed of the four natural-delay 10~km/h paths and compares their mean errors with the withheld 20~km/h pass. For the 25--40~km/h replay, we scale speed along the 20~km/h paths and retain their natural delay sequences.

\subsection{Evaluation Settings}

For RQ1, position error is planar distance to the surveyed mark, an independent spatial reference. For each viewing phase, we calculate the overlay offset offline relative to the physical target viewed from each surveyed mark. The calibration gives $0.02674^\circ$ per pixel. An angular offset $\alpha$ corresponds to $d\tan\alpha$ at distance $d$. For each phase and localization method, errors are summarized across six marks per walk, then across ten walks. The plot also gives position error by mark.

For RQ2, the latency components $T_{\mathrm{RSU}}$, $T_{\mathrm{tx}}$, and $T_{\mathrm{render}}$ and their total are obtained from timestamped messages. Rendering error is the distance between the displayed and reference vehicle positions at display time. The replay and the error decomposition in~\eqref{eq:comp_error} use the same time-stamped reference path from each pass, linearly interpolated to display time for both outputs.

For RQ3, lead time runs from the first displayed Level~2 or~3 conflict warning to estimated direct visibility. On the test approach the geometric visibility boundary is 4.2~m upstream of the conflict point. For scoring, the urgent margin is the time from the first Level~3 display to the trip's reference encounter time on the approach trajectory. A margin greater than 0.5~s counts as on time. A conflict with no urgent display is a miss. A Level~2 or~3 cue on an explicitly non-conflicting approach is a false warning. Yielding trips are scored separately by time to release the warning.

For a straight approach at constant speed $v$ (m/s), let $d_{\rm acq}$ be the distance from vehicle acquisition to the conflict point, $d_{\rm vis}$ the distance from first direct visibility to that point, and $L$ the observation-to-display delay. The first conflict warning (Level~2 or~3) can be issued only after acquisition and within the conflict look-ahead $\tau_2$. Its lead over direct visibility is
\begin{equation}
t_{\rm lead}=\min\!\left(\tau_2,\frac{d_{\rm acq}}{v}\right)-\frac{d_{\rm vis}}{v}-L.
\label{eq:warning_lead}
\end{equation}
We withhold the last P trip in each of the six routine timing--speed cells. From the other eight we take $d_{\rm acq}$ as the median first-cue observation range at 20~km/h and $L$ as the median first-cue delay. We test the model on the six withheld trips.

For RQ4, we linearly interpolate the first crossing of $S_2-S_1=\eta$ between successive server evaluations and record the position at command issuance separately. Switching latency uses the original timestamps of the switch command (P, D) or link loss (R) at the server and the first valid new-source reception at the glasses. The freshness gap is $\max(0,t_{\rm new,disp}-t_{\rm old,obs}-T_{\rm v})$, using the first new display and last old observation. The raw reception interval is $t_{\rm new,rx}-t_{\rm old,rx}$. Fresh coverage extends to the next source if the last old observation is at most $T_{\rm v}$ old at the first new display. In controlled transfers, a position jump is measurable when a cue for the same target exists on both sides. It is the absolute change in longitudinal display error, each frame referenced to the vehicle position at its own display time. In fault trials, withdrawal is timed from fault injection to the first display with the cues removed, and recovery from fault end to the first restored display.

The unit of analysis is a trip, walk, or vehicle pass. We report continuous outcomes as medians or labeled means, with interquartile ranges (IQRs) where appropriate. Policy comparisons use 20,000 bootstrap replicates of the 24 matched blocks to form percentile 95\% intervals. Block resampling keeps the three policy outcomes paired. Each event rate includes all trips in its condition, including conflicts with a missed warning.

\section{Results}

\subsection{Localization and Registration Performance}

With headset-only localization, accumulated drift increased the mean route-end error to \LocErrHeadset{} across \LocTrials{} fixed-route trials on the 50~m walk. Infrastructure-assisted localization correction using roadside LiDAR reduced the mean final error to \LocErrCorrected{}.

\begin{figure}[t]
\centering
\includegraphics[width=248.48390pt]{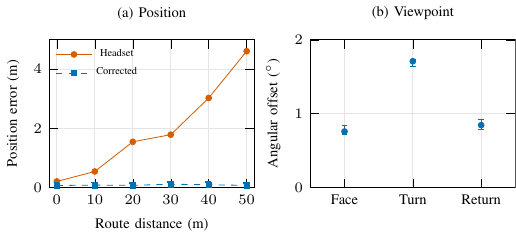}\par
\caption{Registration at six surveyed marks. (a) Ten-walk median per mark. (b) Median and IQR of walk-level angular offsets in three viewing phases.}
\label{fig:registration_results}
\end{figure}

Across the ten registration walks, the median position error across surveyed marks fell from 1.66~m with headset-only localization to 0.085~m with roadside correction. Error fell on every walk. At the 50~m mark in Fig.~\ref{fig:registration_results}(a), the corresponding medians were 4.61~m (IQR 3.85--5.57~m) and 0.069~m (IQR 0.060--0.085~m). The calibrated overlay offset, which includes registration and viewpoint effects, was $0.76^\circ$ facing the target, $1.71^\circ$ during a head turn, and $0.84^\circ$ after returning (Fig.~\ref{fig:registration_results}(b)). At 20~m, the turn and return offsets project to 0.60 and 0.29~m. The offset fell on return in every walk, bringing the median back to within $0.09^\circ$ of the initial facing value.

\subsection{Timeliness and Delay-Compensation Performance}

\begin{figure}[!t]
\centering
\includegraphics[width=242.09332pt]{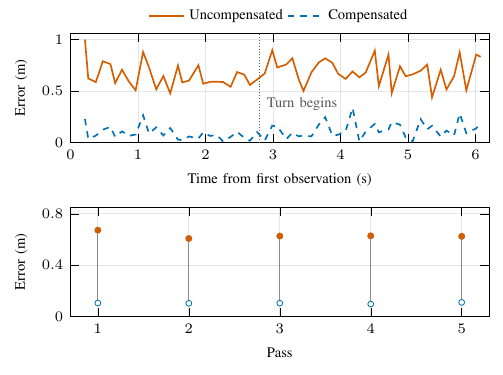}\par
\caption{Five 15~km/h turns at natural delay. Top: frame-by-frame rendering error on the first pass, with turn onset marked. Bottom: uncompensated (filled) and compensated (open) mean errors paired by pass.}
\label{fig:timeliness_results}
\end{figure}

Across \LatencySamples{} timestamped samples, the mean end-to-end latency from infrastructure-side perception to AR visualization was \LatencyTotal{}. The average component delays were \LatencyRSU{} for RSU processing, \LatencyTx{} for wireless transmission, and \LatencyRender{} for rendering, with a 6.4~ms difference between their sum and the end-to-end mean. RSU-side processing accounted for the largest share of the latency, so that compensation is needed even on the local edge path.

For the evaluated vehicle motion, with a mean speed of \RenderSpeed{}, the average rendering error decreased from \RenderErrRaw{} without compensation to \RenderErrComp{} with compensation over \RenderSamples{} samples.
In the benchmark, the 0.5~s prediction error averaged \PredErrHalfSecond{} over 20 samples. At the mean delay, this gives a forecast term of about 0.17~m in~\eqref{eq:comp_error}.

\begin{figure}[t]
\centering
\includegraphics[width=242.10004pt]{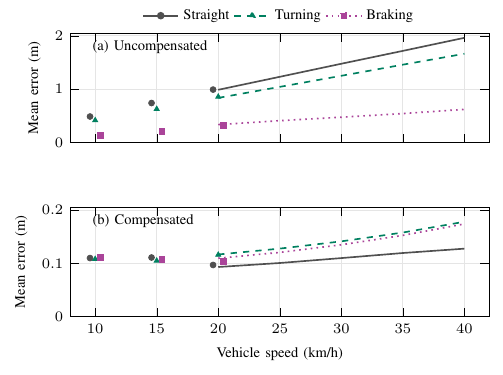}\par
\caption{Rendering error at natural delay. Symbols give the median of five pass means at each measured speed, offset horizontally by maneuver for visibility. Lines give the median of four replayed pass means at each simulated speed.}
\label{fig:envelope_results}
\end{figure}

Compensation reduced mean rendering error in all 85 passes. In five 15~km/h turns at natural delay, pass means were 0.608--0.673~m without compensation and 0.098--0.111~m with compensation (Fig.~\ref{fig:timeliness_results}). Under natural delay, doubling nominal speed from 10 to 20~km/h increased median uncompensated error from 0.49 to 0.99~m on straight paths (Fig.~\ref{fig:envelope_results}). The corresponding predictions from $vT_{\rm total}$ at the benchmark mean delay are 0.49 and 0.98~m. Uncompensated errors also doubled in turns and reached 0.32~m under braking. After compensation, median errors across all nine speed--maneuver cells lay between 0.097 and 0.116~m. Across 85 passes, the median pass-mean one-step forecast error was 0.197~m, using frames with reference positions at both ends of the forecast interval.

At 15~km/h on straight paths, mean rendering error across five passes fell from 0.735 to 0.114~m under natural delay, from 1.563 to 0.144~m with 200~ms added, and from 1.152 to 0.124~m with 100~ms added and $\pm50$~ms jitter. For the natural-delay passes, we evaluated~\eqref{eq:comp_error} on frames with reference positions at both ends of the forecast interval. On that subset the mean residual was 0.113~m. The weighted observation and forecast terms each averaged 0.064~m, and path and timing contributed 0.002 and 0.003~m to the bound.

Across the 17 conditions, the median absolute differences between the replay estimates and the held-out pass means were 0.011~m (uncompensated) and 0.008~m (compensated). Doubling the 10~km/h replay speed gave compensated errors of 0.150, 0.146, and 0.160~m for straight motion, turning, and braking. The respective withheld 20~km/h traces gave 0.102, 0.106, and 0.099~m. In this check, scaling the forecast error with speed overestimated the measured compensated error by 0.04--0.06~m. At a simulated 40~km/h, uncompensated error reached 1.96~m on straight paths, and compensated error ranged from 0.13 to 0.18~m across maneuvers.

\subsection{Hazard Notification and Blind-Spot Assistance Outcomes}

\begin{figure}[t]
\centering
\includegraphics[width=0.99\columnwidth]{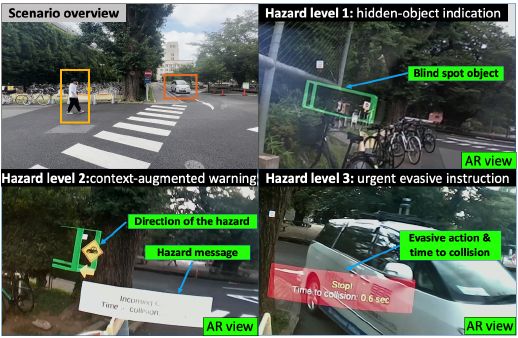}
\caption{Representative blind-spot assistance outputs in the single-intersection hazard scenario: scenario overview, Level~1 hidden-object indication, Level~2 context-augmented warning, and Level~3 urgent evasive instruction.}
\label{fig:hazard_notification_results}
\end{figure}

In all \ScenATrials{} fixed-route trials of Scenario~A, staged blind-spot cues preceded direct LoS exposure (Fig.~\ref{fig:hazard_notification_results}).

With the proposed policy, all 14 routine conflict approaches produced a warning before the estimated visibility boundary. In all 14, the first frame showing the vehicle carried a Level~2 warning. The median lead was 8.32~s (IQR 7.54--8.75~s) across both releases, with medians of 8.32 and 8.29~s for nominal and early release. Under P, the Level~3 cue appeared with a median 4.77~s left to the reference conflict (IQR 4.75--4.80~s). Each policy met the delivery criterion in 14/14 routine conflict approaches (exact 95\% binomial interval per policy, 76.8--100\%). Across the three policies, one of 21 non-conflicting approaches generated a false high-level warning (distance-only selection, vehicle passing early). All nine yielding trips cleared the cue, with a median release time of 0.56~s. Table~\ref{tab:policy_results} gives the counts by policy.

The straight-approach replay used $d_{\rm acq}=44.76$~m estimated from the 20~km/h traces. In the four 10~km/h P trips, the first updates showing the vehicle placed it 27.2--28.4~m from the conflict point, around the horizon distance $v\tau_2=27.8$~m. With $L=0.171$~s,~\eqref{eq:warning_lead} predicts 8.32~s of lead at this speed (observed median 8.31~s). Across six withheld trips the median absolute discrepancy was 0.03~s. Equation~\eqref{eq:warning_lead} places the transition from horizon-limited to range-limited warning at $d_{\rm acq}/\tau_2=16.1$~km/h. At 40~km/h the model predicts acquisition 4.03~s before conflict. The vehicle is then within the Level~3 threshold, and the displayed warning precedes direct visibility by 3.48~s. If a track were available at the 62~m entry line at the same speed, acquisition would occur 5.58~s before conflict, allowing a Level~2 cue and 5.03~s of displayed lead. To issue Level~3 at its nominal threshold requires $d_{\rm acq}\ge v\tau_3$, or 55.6~m at 40~km/h.

\subsection{Multi-RSU Continuity and Failure Handling}

\begin{figure*}[t]
\centering
\includegraphics[width=0.99\textwidth]{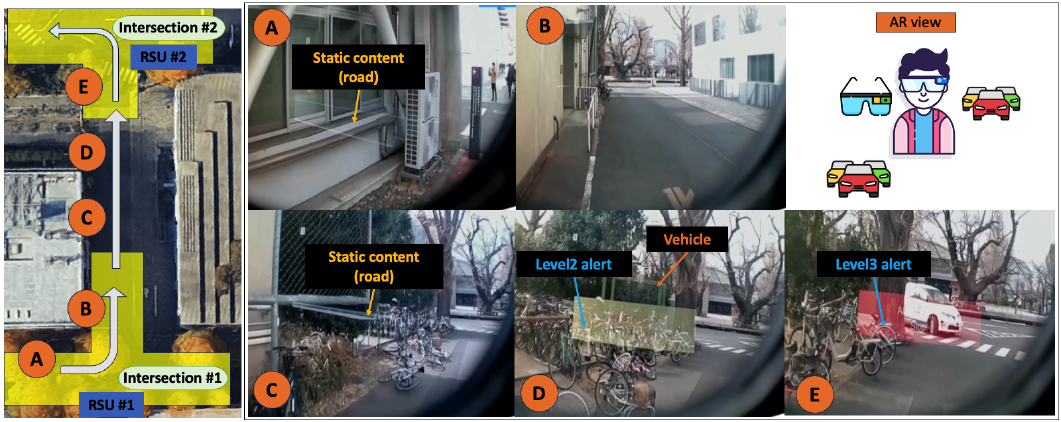}
\caption{Field demonstration of route-level service continuity across RSUs, showing pedestrian movement across two intersections, proactive serving-RSU transition, safe-road-space guidance before hazard emergence (A, B, and C), and restored hazard-warning delivery after the transition (D and E).}
\label{fig:continuity_results}
\end{figure*}

In all \ScenBTrials{} fixed-route traversals of Scenario~B, the serving-RSU transition completed and the local assistance pipeline resumed in the new RSU domain (Fig.~\ref{fig:continuity_results}).

\begin{table}[t]
\caption{Routine Policy Outcomes at the Glasses. Results for Heading-Aware (P), Distance-Only (D), and Reactive (R) Selection. Times in Seconds.}
\label{tab:policy_results}
\centering
\renewcommand{\arraystretch}{1.15}
\setlength{\tabcolsep}{2.7pt}
\footnotesize
\begin{tabular}{@{}l*{3}{r}@{}}
\toprule
Outcome & P & D & R \\
\midrule
\multicolumn{4}{@{}l}{All trips (24 per policy)}\\
Switch position (m), median & 19.55 & 30.09 & 37.91 \\
Switching latency, median & 0.319 & 0.380 & 2.647 \\
\quad IQR & 0.299--0.361 & 0.318--0.440 & 2.338--2.855 \\
Raw reception interval, median & 0.212 & 0.274 & 2.534 \\
Freshness gap, median & 0 & 0 & 2.21 \\
\quad IQR & 0--0 & 0--0 & 1.89--2.39 \\
Trips with a gap & 1/24 & 4/24 & 24/24 \\
\midrule
\multicolumn{4}{@{}l}{Conflict trips (14 per policy)}\\
First warning after new reception$^{a}$ & & & \\
\quad Nominal release, median & 11.12 & 2.99 & $-5.02$ \\
\quad Early release, median & 10.82 & 2.02 & $-6.70$ \\
Old and new frames at Level 2/3 & 0/14 & 0/14 & 13/14 \\
Urgent margin, median (minimum) & 4.77 (4.73) & 4.77 (4.74) & 4.38 (2.32) \\
On-time urgent cues & 14/14 & 14/14 & 14/14 \\
\midrule
False warnings on non-conflicts & 0/7 & 1/7 & 0/7 \\
Cues cleared on yielding trips & 3/3 & 3/3 & 3/3 \\
\bottomrule
\multicolumn{4}{@{}l}{$^{a}$Negative values indicate a warning before reception.}
\end{tabular}
\end{table}

\begin{figure}[t]
\centering
\includegraphics[width=242.09637pt]{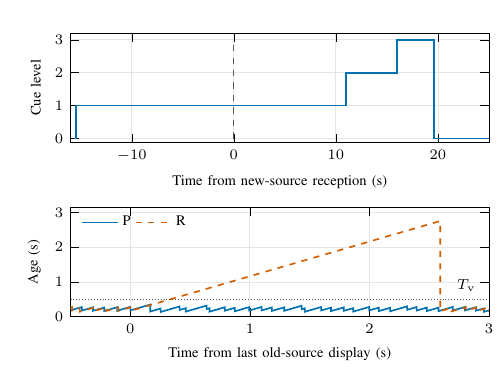}\par
\caption{Top: cue level in a controlled heading-aware transfer, aligned at first new-source reception. Bottom: observation age in the first matched routine conflict block, aligned at each last old-source display. Age resets at the display time of each received update. The 0.5~s line marks expiry of the last observation.}
\label{fig:transition_timeline}
\end{figure}

Table~\ref{tab:policy_results} reports the 72 routine trips. P switched earlier along the route than D in all 24 matched blocks. Interpolating the logged scores showed that P crossed the switching threshold a median of 9.76~m earlier than D across matched pairs. The straight-route model in~\eqref{eq:heading_advance} predicts 9.79~m. P issued the switch command a median of 10.57~m earlier along the route (95\% interval 10.48--10.70~m). The median advance in elapsed trip time was 8.35~s.

Both proactive policies completed transfer before the first conflict warning in all 14 conflict trips. From nominal to early release, the median interval from new-source reception to that warning fell from 2.99 to 2.02~s with distance alone and from 11.12 to 10.82~s with heading (Table~\ref{tab:policy_results}). Median freshness gaps were zero for both proactive policies and 2.21~s with reactive roaming (paired P--R reduction 2.21~s, 95\% interval 2.00--2.37~s). Figure~\ref{fig:transition_timeline} shows how observation age crossed the validity limit in one matched comparison. In all 14 reactive conflict trips, the warning on the last old-source frame expired before the first new-source display. In 13 trips the new frame again warned about the same vehicle. In one it showed no warning. The median urgent margin was 4.38~s with reactive roaming and 4.77~s with either proactive policy. The minimum was 2.32~s under R, 4.73~s under P, and 4.74~s under D.

The controlled transfers tested P with the vehicle already on display at the switch (Fig.~\ref{fig:transition_timeline}). All six transfers preserved the vehicle identifier. The median absolute change in longitudinal display error was 0.027~m (range 0.005--0.053~m). In five transfers, the last old-source frame and the first new-source frame both showed a Level~1 cue. In the scripted escalation, the Level~3 cue appeared 3~ms after the glasses received the new RSU's update. When the first new frame appeared, the last old observation was 0.351--0.472~s old in three transfers and 0.572--0.682~s old in the other three. Only the latter crossed the 0.5~s validity limit, leaving gaps of 0.072--0.182~s.

In the twelve deliberate old-track loss cases, all six D trips and four of six R trips delivered the urgent cue on time. Both hazard and road-context cues were withdrawn in the link and sensing outages. After link interruption the median cue-withdrawal time was 0.546~s, and display resumed 0.238~s after connectivity returned. When perception stopped with the link up, the corresponding medians were 0.578 and 0.212~s (five trials per fault). With the wide-area server disconnected, the glasses received new Level~2 and~3 states from the serving RSU in all five approaches. A subsequent transfer requires the supervisory server.

The demonstration video is available online~\cite{demo_video}.

\section{Conclusion}

The hierarchical DT extends pedestrian blind-spot assistance from one intersection to a route by anticipating the next serving RSU.
Under both release conditions, the new RSU was ready before the first conflict warning, with a median lead of about 11~s for heading-aware selection and 2--3~s for distance alone. Reactive roaming interrupted an active warning in all 14 conflict trips. In 13, the first frame from the new RSU again warned about the same vehicle. The median freshness gap across reactive trips was 2.21~s. All six controlled heading-aware transfers preserved the displayed vehicle's identifier. Across the ten walks, the median corrected position error was 0.085~m. Compensation reduced rendering error in every vehicle pass, and the glasses withdrew expired cues after link and sensing loss. The first conflict warning under the proposed policy preceded estimated direct visibility by a median of 8.32~s. In the constant-speed model for a straight approach at 40~km/h, issuing Level~3 at its 5~s threshold requires acquisition at least 55.6~m before conflict. Future work will extend the service to standards-based V2P messaging and test pedestrian responses to spatially registered cues.

\vfill

\end{document}